# Distance sampling with acoustic classification confidence scores

Alison Johnston[1], Vincent Lostanlen[2], Tiago A. Marques[1,3], Oliver Metcalf[4], Danielle Harris[1], Morgan Ziegenhorn[5], Sophie Palmer. Bronte Stones, Simon Dobson[6], Stephen T. Buckland[1], Holger Klinck[7], Martin Cox[8].

[1]Centre for Research into Ecological and Environmental Modelling, School of Mathematics and Statistics, University of St Andrews, St Andrews, UK

[2]Nantes Université, École Centrale Nantes, CNRS, LS2N, UMR 6004, F-44000 Nantes, France

[3]Departamento de Biologia Animal, Centro de Estatística e Aplicações, Faculdade de Ciências da Universidade de Lisboa, Portugal

[4]Lancaster Environment Center, Lancaster University, LA1 4YQ, UK

[5]Manomet Conservation Sciences, Inc., Manomet, Massachusetts 02360, USA

[6]School of Computer Science, University of St Andrews, St Andrews, UK

[7]K. Lisa Yang Center for Conservation Bioacoustics, Cornell Lab of Ornithology, Cornell University, 159 Sapsucker Woods Road, Ithaca, NY 14850, USA

[8]Integrated Digital East Antarctica (IDEA), Australian Antarctic Division, 203 Channel Highway, Kingston, TAS 7050, Australia

# Abstract

Acoustic surveys are increasingly valuable for monitoring biodiversity. However, current analyses typically do not estimate detectability or use information from the machine learning classifier. We present an extension of distance sampling that uses the confidence scores from a machine learning classifier to estimate detectability and density of vocalisations.

We model both the probability of detection and the classifier confidence score as functions of distance to the sound source. These functions are then used to define an effective area surveyed similar to traditional distance sampling. We propose a two-stage survey design in which the first survey uses known distances to parameterise the models of detection and classifier confidence score. These estimates are applied to data collected from passive acoustic sensors to estimate the density of species vocalisations.

Simulations show that our method produces more precise estimates of vocalisation density than using a threshold on the confidence scores. However, when there is substantial unmodelled heterogeneity in the relationship between confidence score and distance, there is a small negative bias in estimates of vocalisation density (3-7%). By accounting for variation in detectability across different habitats and conditions, our method can improve the precision of density estimates and support better decision-making in conservation biology.

# 1 Introduction

Abundance or density of animals is commonly seen as the most desirable metric to monitor wildlife populations and trends (Borchers et al. 2010). Distance sampling is a well-established method to estimate animal density, by estimating the detectability of animals or their signs or vocalisations (Buckland et al. 2015). Estimates of detectability are required to obtain reliable estimates of density and biodiversity (Buckland et al. 2011). Ignoring detectability can be particularly problematic if it varies across habitats or seasons (Anderson et al. 2015) or when estimating multi-species metrics of biodiversity (Buckland et al. 2011; MacNeil et al. 2008).

For animals that vocalise, recent advances in technology have led to a rapid increase in passive acoustic monitoring of animal populations (Parisi et al. 2025; Ward et al. 2012). Distance sampling can be used with acoustic data to estimate the detectability of vocalisations (Marques et al. 2013) and subsequently the density of animals where there is sufficient information on the rate of vocalisations per individual (Pérez-Granados et al. 2021). Distance sampling with acoustics typically relies on an array of detectors to localise sounds (Sebastián-González et al. 2018; Darras et al. 2018; Yip et al. 2017) and estimate distances. This process is resource intensive, sensitive to equipment failure, and can be challenging in some environments. Distances have also been estimated based on acoustic characteristics (Yip et al. 2017; Darras et al. 2018; Hedley et al. 2021), although these relationships need accurate calibration and can be statistically noisy (Darras et al. 2018). Most passive acoustic ecological studies use dispersed sensors that do not permit estimates of distance, and detectability is subsequently ignored.

Species identifications from passive acoustic data are typically produced by machine learning classifiers and most of these classifiers produce a confidence score that indicates the relative reliability and prediction accuracy (Wood and Kahl 2024). The intensity of an acoustic signal generally decreases with distance (Haupert et al. 2023; Pérez-Granados 2023a; Piña-Covarrubias et al. 2019; Knight and Bayne 2019; Thode et al. 2020), reducing the signal-to-noise ratio (SNR) and often leading to lower classification confidence scores with increasing distance. Whilst other factors lead to variation in confidence scores at any given distance, on average there is a decrease in confidence scores with distance (Knight and Bayne 2019; Pérez-Granados 2025). Therefore, if there is a relationship between distance and confidence score, then modelling the confidence score will provide more information than the binary detections. However, the vast majority of studies use an arbitrary threshold to convert confidence scores above the threshold to species detections, losing much of the information within the confidence scores (Clink et al. 2023).

Estimating detectability with confidence scores is an important direction for acoustic ecology (Pérez-Granados and Traba 2021). Previous work has used confidence scores to relate to *detectability of species* within the occupancy modelling framework (Rhinehart et al. 2022) and to estimate false positives in acoustic spatial capture-recapture (Wang et al. 2024). However, we are not aware of work using confidence scores within a distance sampling framework to estimate detectability of acoustic signals, which is required to estimate animal density.

Here we present a novel distance sampling method that uses the machine learning classifier confidence scores. The first step uses an experiment that collects data from acoustic sensors to quantify both probability of detection and the reduction in acoustic classification confidence with increasing distance between the acoustic source and the sensor. To achieve this, we create an innovative adaptation to distance sampling, using the classification confidence as the response and distance as a predictor to estimate detectability. We demonstrate this adaptation with simulations and with field data from two example bird species and the commonly used bird classifier BirdNET (Kahl et al. 2021). Using the information intrinsically embedded within the confidence score we model the change in confidence score with distance to estimate detectability. Additionally, this allows us to use all confidence scores and removes the trade-off with sample size incurred when using a threshold on the confidence scores (Knight et al. 2017a). In the second step we apply the results of the detectability analysis to a network of unlinked single-sensors and estimate vocalisation density of the species classified by machine learning. Importantly our two-step approach eliminates the technical requirements of using a time-synchronised dense-sensor acoustic array to estimate density of vocal cues. Our method can be used to estimate density from acoustic data while accounting for heterogeneity in detectability.

## 2 Acoustic classification distance sampling

### *2.1 Overview*

We present a two-step method to estimate density of animal vocalisations. In step 1 we use our novel approach to estimate detectability of vocalisations with acoustic sensors using confidence scores (Figure 1). Step 2 is a multi-sensor main survey to which we can apply the estimates of detectability from step 1. In the rest of this section on statistical methods we provide a brief background on conventional distance sampling, then describe the two steps of our method.

### *2.2 Conventional distance sampling*

Distance sampling is a well-established method to estimate detectability of individual animals or their cues (Buckland et al. 2015). These cues can be vocalisations that can be transformed to animal density through information about the per-animal cue production rate (Marques et al. 2013). A fundamental component of distance sampling is the detection function $g(r)$ that represents the probability of detection as a function of distance $r$. This can be converted to an

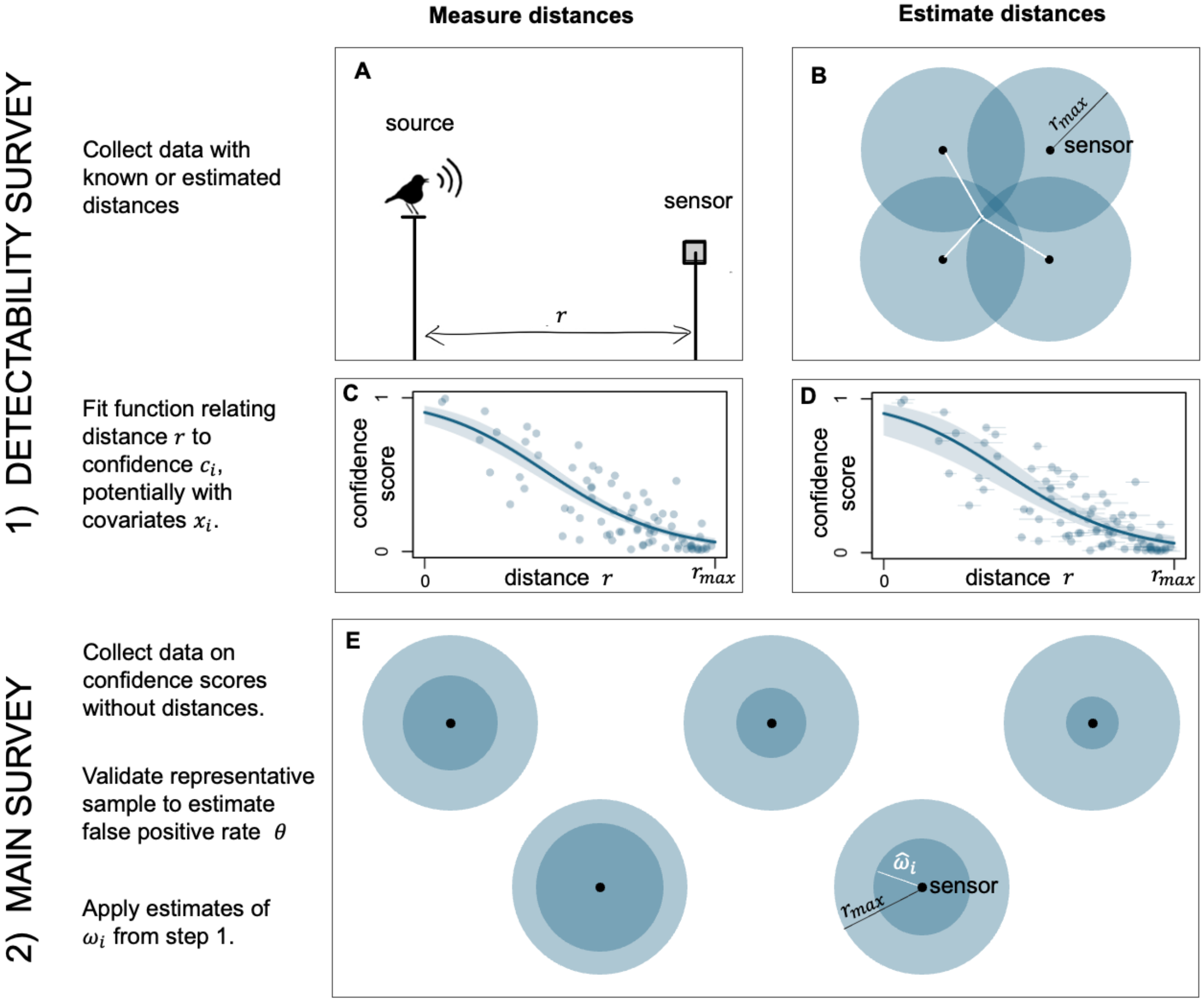

**Figure 1.** Schematic diagram of the framework we present. Step 1 is the detectability survey and involves collecting data on confidence scores with A) known distances or B) estimated distances from a sensor array. Then a model is fitted to describe how the confidence score changes with distance: panel C is a simulated example with known distances and panel D with estimated distances (which leads to higher uncertainty in the fitted model). Step 2 involves E) a main survey without known distances and then applying the estimates of the effective detection radius from Step 1 to the data in subsequent analyses.

effective survey area defined by an effective detection radius $\hat{\rho}$ (Marques et al. 2013; Buckland et al. 2015). The density of cues per unit area per unit time $D_c$ can then be estimated (Buckland et al. 2015) as:

Equation 1:

$$\hat{D}_c = \frac{1}{K\pi} \sum_{k=1}^{K} \frac{n_k}{T_k \, \hat{\rho_k}^2}$$

where $K$ is the number of sensors, $n_k$ the number of detected cues at sensor $k$, $T_k$ the total survey time at sensor $k$, and $\hat{\rho}_k$ the radius of the effective area surveyed by sensor $k$. A circle radius $\rho$ defines an area which if it was perfectly surveyed (i.e. all cues detected) would on average detect as many cues as if surveying the full point count area with imperfect detectability. Information on cue rate per individual, allows estimates of the abundance of animals:

Equation 2:

$$\hat{N} = \frac{A\hat{D}_c}{\hat{\eta}}$$

where $\hat{\eta}$ is an estimate of the average number of cues produced by an animal per unit of time, in the same units as $T_k$, and $A$ is the area of the region covered by the survey, in the same spatial units as $\underline{\rho}$. Information on cue rate is usually derived from field studies or tags on individual animals (Pérez-Granados et al. 2021; Hutschenreiter et al. 2024). It is also important to consider heterogeneity in cue rate among individuals and the precision on the estimate of cue rate (Medina and Francis 2012). See supplementary material for further information.

### *2.3 Acoustic distance sampling step 1: The detectability survey*

As the distance between the sensor and the source increases, sound attenuation of the acoustic signal impacts both the probability of detection and the confidence scores of detected signals. This attenuation reduces the SNR on the recording and subsequently the ability of the classifier to identify the signal and confidently identify the species (Haupert et al. 2023; Borelli et al. 2014). Note that this decline in confidence score with distance is not typically linear (Pérez-Granados 2025). We use this decline in probability of detection and change in confidence score with distance as the basis of a new approach to distance sampling with acoustic data.

Our approach requires a small set of data with known distances to the sound source, which is obtained by the ‘detectability survey’ (Figure 1) (Potts et al. 2012; Amundin et al. 2022; Marques et al. 2009). This can be achieved with experiments with known distances between the sensor and sound source (Figure 1A). Alternatively, distances can be estimated with a dense sensor array set-up for localisation (Figure 1B). The data resulting from the detectability survey contains: distances to confirmed vocal cues, information on whether the classifier detected the vocalisation as the correct species (binary detection/non-detection), and an associated confidence score. These could be analysed as binary detection/non-detection data (Buckland 2006; Potts et al. 2012; Marques et al. 2009). However, if the classification confidence score contains additional information, the inference will be stronger by also using the confidence scores. The combination of detections and confidence scores are here defined as an ‘*Acoustic classification detection function*’ that captures both the probability of detection and the changing expectation of confidence score with distance.

We model both the probability of detection and confidence score as a function of distance between vocal cue and sensor. First a Bernoulli model uses detected/not detected as a response to estimate the probability of detection $g(r)$ as a function of distance $r$. There are non-detections because the data from the detectability survey has confirmed signals that the classifier did not detect. Here we use all detected calls (Figure S1B), but in some situations it may be appropriate to apply a low confidence score threshold (Figure S1A). Second, we use beta regression to model $m(r)$ the decrease in confidence scores of the detected vocal cues with distance (Figure S1C). Therefore the expected confidence $c$ of a cue at distance $r$ is the product of the probability of detection $g(r)$ and the average value of the confidence score when detected $m(r)$ (Figure S1D).

To estimate the expected confidence within a surveyed area we need to consider the distribution of cues in relation to the sensor, i.e. the PDF of distances $r$ between cues and the sensor. Following conventional distance sampling, we define this distribution of distances as $\pi(r)$, (which from context will be distinct from the value of $\pi = 3.14$). With point counts, we assume that if the sensors are randomly located, the distribution of calls with respect to a sensor will linearly increase with distance $r$ (a triangular distribution). Therefore, we can calculate the total expected confidence within a surveyed area around a sensor as the integral of the product of the distribution of cues, the probability of detection, and the confidence conditional on detection:

Equation 3:

$$\pi\omega^2 = \int_0^{r_{max}} \pi(r)g(r)m(r)dr$$

The right hand side of Equation 4 defines the expected sum of classification confidence scores detected from a sensor, which can be visually considered as volume of Figure 2A. To facilitate the calculation of density, this integration is converted to a radius $\omega$. This radius defines a cylinder with circle area $\pi\omega^2$ and height 1 (Figure 2B). This cylinder has the same volume as the expected sum of confidence scores and therefore provides a convenient way to summarise the effective area sampled by the sensor. This echoes the effective area surveyed in conventional distance sampling, but here defines an area defined by the circle $\pi\omega^2$ which has the same expected sum of confidences if all vocalisations were detected and all confidences were 1, as the sensor will detect with imperfect detection and confidence scores declining with distance. This can be seen as a generalisation of conventional distance sampling, as if all detected vocal cues had confidence scores of one, the integrand in Eqn 3 reduces to $\pi(r)g(r)$. In this case, $\omega$ becomes $\rho$ from conventional distance sampling (Buckland et al. 2015).

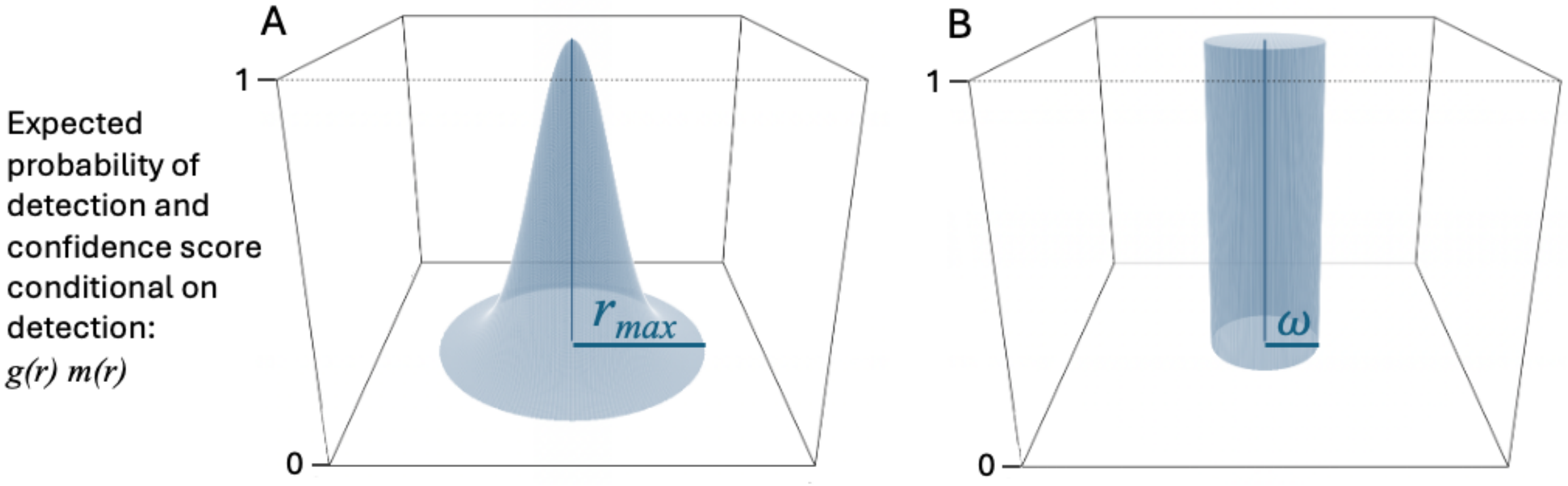

**Figure 2**. Schematic example of the acoustic classification detection function. Panel A indicates the decline with distance from the sensor (vertical line) of the response, which is the product of the probability of detection $g(r)$ and the confidence score conditional on detection $m(r)$. Panel B shows a cylinder with the same volume as underneath the bell shape in panel A. The cylinder in panel B is defined by radius $\omega$ and height 1. Therefore the expected sum of confidence scores from a sensor with imperfect detection (A) is the same as the same as a sum of confidence scores if all vocalisations within the area $\pi\omega^2$ were detected with confidence score = 1 (B).

All classifiers produce classification confidence scores and these are often available to the user of the software. The confidence scores from BirdNET and many other classifiers are on the scale (0, 1), but they are not probabilities (Wood and Kahl 2024). For this analytical framework, they are not required to be probabilities, simply that there is a monotonically decreasing relation between the classification score and the probability of a correct classification - which is the case by definition. Our equations assume confidence scores to be bounded (0,1) as this simplifies the estimators, but this is not strictly required for this framework.

There are several important considerations in the data collection of the detectability survey. Firstly, all recordings must have the confirmed presence of the target species making sounds. The recording length chosen will also be used to analyse data from the main survey, so selecting a pragmatic length that will work for both surveys is important. Importantly, acoustic recordings from the detectability survey in which the target is present but was not identified by the classifier must be included as non-detection data points. This ensures that the fitted confidence function describes both variation in probability of detection and variation in confidence scores. We explicitly estimate detection probability at the sensor. This represents a clear advantage over conventional distance sampling, which typically assumes perfect detection at the sensor and density estimates will be biased low if this assumption is not met (Burt et al. 2014).

A second consideration in the detectability survey is defining a maximum detection distance between the sound source and the sensor within the survey. The main survey (see below) has no maximum distance and will record all detections possible. Therefore, the detectability survey is required to estimate the detectability up to at least this maximum possible detection distance (Winiarska et al. 2024). As this is not known in advance, one of the purposes of the detectability survey is to collect data at far enough distances that detection probability is close to zero, i.e. virtually all sounds produced at that distance will not be detected by a classifier. This value is defined as $r_{max}$ or the maximum distance of plausible detection for a combination of species, environment, hardware, and software. There are situations in which animals are detected at very long distances. In these cases a low confidence score threshold can be used to convert some detections into non-detections and reduce the effective distance of furthest detection.

Third, detectability typically varies with environmental characteristics. Similarly to multiple covariate distance sampling (Buckland et al. 2006), covariates that affect the acoustic classification detection function can be added to the model, such as habitat, weather, or acoustic characteristics. We can then estimate $\omega$ for any combinations of the model covariates. If the assumptions are met, then $\pi\omega^2$ can be considered the area surveyed with perfect detectability.

### *2.4 Acoustic distance sampling part 2: The main survey*

The estimate of probability of detection and confidence scores can then be used to estimate the number of vocalisations within the area surveyed from a more extensive passive acoustic survey without requiring detection distances (Figure 1E). The $\hat{\omega}_k$ defines the radius of a cylinder with height 1 that has the same volume as the integral under the combination of $\pi(r)p(r)m(r)$ (Equation 3) for sensor $k$ (Figure 2). The integral under this curve can also be defined as the expected sum of confidence scores per unit time. It is used to divide the sum of the observed confidence scores $c_{k,i}$, where $i = 1, \ldots, n_k$ indicates cue $i$ from sensor $k$, from data from the main survey with unknown distances. This is used to estimate the density of cues $D_c$ per unit area and time. Here we adapt Equation 1:

Equation 4:

$$\hat{D}_c = \frac{1}{K\pi} \sum_{k=1}^{K} \frac{\sum_{i=1}^{n_k} c_{k,i}}{T_k \, \hat{\omega}_k^2}$$

where $c_{k,i}$ is the confidence score of observation $i$ at point $k$. Here we use the sum of confidences $c_i$ instead of the number of detections $n_k$.

We can generalise Eqn 4 to estimate the average density of cues, when detectability varies by individual cue. In this case we estimate an omega $\hat{\omega}_{k,i}$ for each detected cue $i$ within each point count $k$. This only provides an advantage when we model $\omega$ as a function of other covariates in addition to distance. Here we can use this more refined estimate of $\omega$ to estimate density:

Equation 5:

$$\hat{D}_c = \frac{1}{K\pi} \sum_{k=1}^{K} \frac{1}{T_k} \left( \sum_{i=1}^{n_k} \frac{c_{k,i}}{\hat{\omega}_{k,i}^2} \right)$$

The assumptions of our formulation differ from traditional distance sampling. Here there is no longer an assumption that detection or confidence are 1 at distance 0 (conventionally stated as $g(0) = 1$). Also we assume that the data collection conducted to estimate the acoustic classification detection function, includes distances beyond the maximum at which the sensors can detect and classify the species. This assumption can be assessed with the estimate of the function, looking for it to be close to zero at the furthest distances. We also assume that the distribution of environmental conditions that affect classification are the same in the detectability survey and main survey. This assumption can generalise to assume that the average conditions can differ, but that heterogeneity in detectability is described by covariates available for modelling. Similarly, the detectability and the main surveys should also use the same hardware, software, and cover similar ranges of environmental conditions.

Conventional distance sampling assumes that there are no ‘false positives’. This rarely holds in traditional ecological surveys (Miller et al. 2012) and also will rarely hold with passive acoustic monitoring. False positives will tend to positively bias the abundance estimate. Given the density estimates are based on the sum of confidence scores (Equations 4 & 5), the relevant information about false positives is the sum of confidence scores for the false positives, relative to the sum of all confidence scores. If these can be quantified from a representative sample of data, then the false positive rate $\theta$ can be estimated as:

Equation 6:

$$\hat{\theta} = \frac{\sum_{i=1}^{FP} c_i}{\sum_{i=1}^{q} c_i}$$

where $q$ is the number of confidence scores ($c_1, \ldots, c_q$) that are assessed for accurate classifications and $FP$ are the number of those $q$ classified vocalisations that are assessed to be false positive species identifications. Therefore $\hat{\theta}$ is the proportion of all summed confidence scores that are false positives. If the confidence values of false positives are low and/or there are few false positives, the impact on the abundance estimate will be negligible (Navine et al. 2024). The data to estimate $\hat{\theta}$ is a manually assessed representative subset of the main survey data to ascertain which of the records are true positive and false positive detections (Knight et al. 2020). It is critical that the subset is representative, because false positive rates are context dependent. One way to achieve this representative sampling is a random sample of all detections of the species. Following estimation of the false positive rate, density of cues can be estimated by adjusting Eqn 5 (or equivalently Eqn 4) to account for false positives:

Equation 7:

$$\hat{D}_c = \frac{(1 - \hat{\theta})}{K\pi} \sum_{k=1}^{K} \frac{1}{T_k} \left( \sum_{i=1}^{n_k} \frac{c_{k,i}}{\hat{\omega}_{k,i}^2} \right)$$

This is analogous to the overall cue counting equation in Marques et al. (2013, eq. 12). As above, abundance can then be estimated using Equation 2.

## **3 Simulations**

### *3.1 Simulating data*

We created computer-based simulations to assess the performance of our methods for both the detectability and main surveys. For both the detectability survey and the main survey, we simulated the probability of detection $g(r)$ to be a half normal, with probability of detection 1 at distance 0. We simulated $m(r)$ as a hazard rate function with a declining confidence score with distance. We applied three levels of unmodelled statistical noise to the relationships: none, moderate and high. Statistical noise was added to both the probability of detection $g(r)$ and the confidence scores $m(r)$. The parameters for statistical noise were determined from field data (section 4.1) for the wren (*Troglodytes troglodytes).* This statistical noise was designed to represent an array of environmental or vocalisation characteristics that lead to variation in $g(r)$ and $m(r)$ at a given distance $r$.

To simulate the detectability survey we created 100 data points with known distances uniformly distributed between 0–200 m and no false positives. To simulate the main survey, we simulated 10 separate sensors each with an average of 100 vocalisations produced around them, with unknown distances (only some of which were detected). We also added false positives to be randomly distributed across sensors and to be on average 0.10 of all detections. See supplementary materials for further details of the simulation parameters.

### 3.2 *Analysing the simulated detectability survey*

We analysed each of the simulated datasets with two different approaches (Figure 3). The first approach was an analysis of an experimental detectability survey using a more conventional method. We converted confidence scores to binary detections/non-detections using a threshold confidence score of 0.5, which is typical in ecological studies (Pérez-Granados 2023b). We then analysed these data with a logistic regression with the probability of detection as a function of distance (Figure 3B). This enabled us to estimate $\hat{\rho}$ which is the radius of the effective area surveyed from conventional distance sampling point counts.

Second, we analysed the confidence scores with a zero-inflated beta regression (Figure 3D). Non-detections were given confidence scores of 0, so the zero-inflated component modelled the probability of detection $g(r)$. The second part modelled the confidence score conditional on detection $m(r)$ with a beta regression. As exact 1’s are not permitted in a beta regression, we converted these 1s to values of 0.9995 (we found little sensitivity to this value). Exact 0’s were already omitted as this second part only modelled confidence scores of the detected vocalisations. Using this model we estimated $\underline{\hat{\omega}}$ as described in Eqn 3.

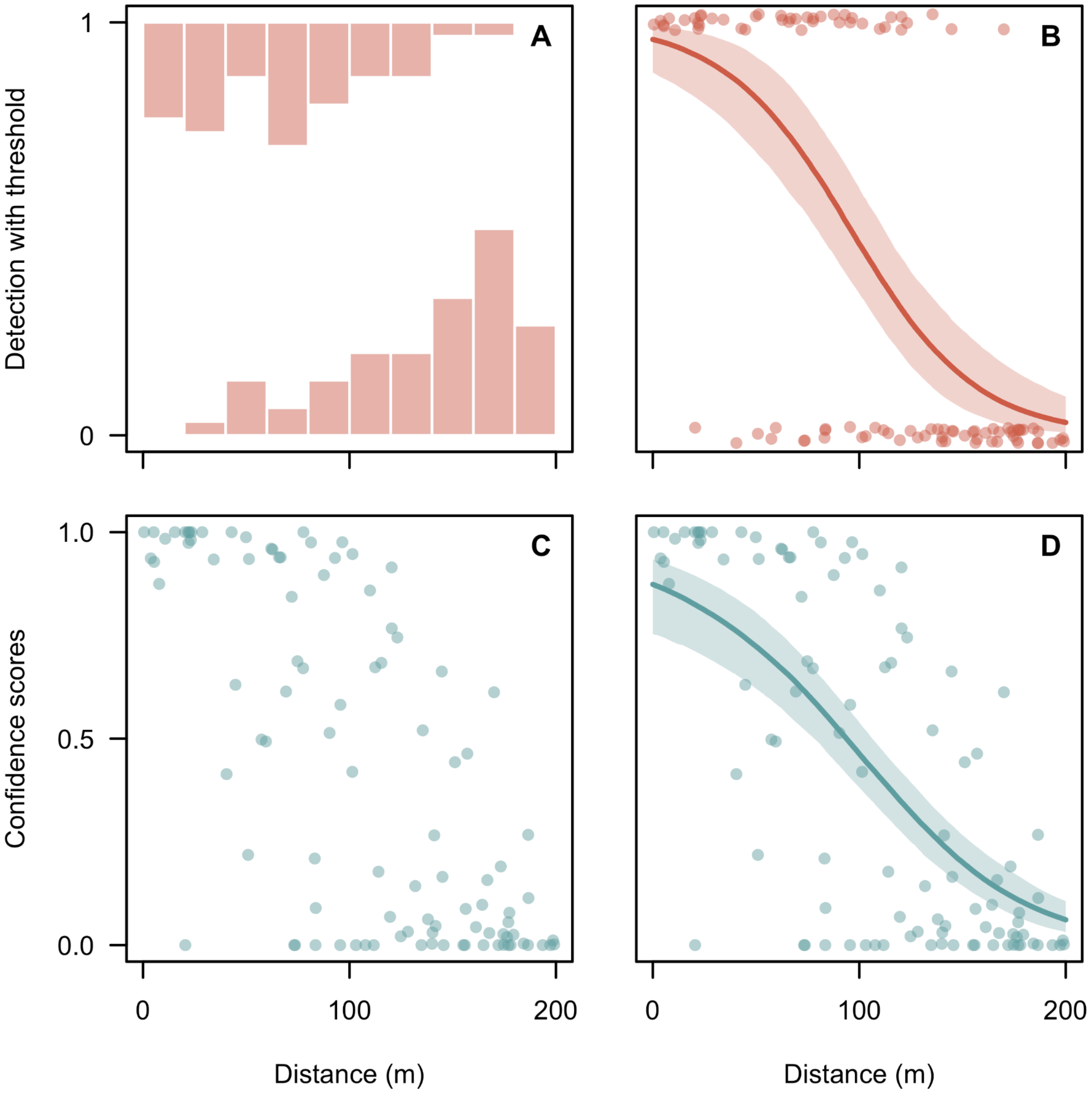

**Figure 3.** Simulations to compare acoustic data and traditional detection data for the estimation of distance detection functions. These two models all use data from the same simulation with high statistical noise. They represent data from a detectability survey with known distances, no false positives, and a known detection/non-detection and confidence score. The left-hand column shows the raw data used to estimate the detection functions and the right-hand column the estimated detection functions and credible intervals. The upper row (A, B) uses a threshold of 0.5 on the classification confidence data to select those sounds that were ‘detected’ and any detection with a confidence score below 0.5 is considered a non-detection. A Bayesian logistic regression was used to fit the model in panel B. The lower row (C, D) uses the classification confidence scores and fits a zero-inflated-beta regression. In the fitted curves, the shaded areas indicate 95% credible intervals and the solid coloured line the median posterior expected value.

We analysed the data with both approaches using a Bayesian framework using the R package *brms* (Bürkner 2017) which uses Stan (Carpenter et al. 2017). We used a burn-in of 2000 iterations, and 5000 iterations thereafter, which we found gave good convergence. We calculated 95% credible intervals and a posterior median prediction on the estimate of $\rho$ (for approach 1) and $\omega$ (for approach 2) using 1000 draws from the posterior.

## 3.3 *Analysing the simulated main survey*

We set the true abundance of vocalisations in the main simulated survey at 1000. For approach one, we estimated the abundance of vocalisations by counting the detected vocalisations $n$ and used Eqn 1 with the estimate of $\rho$ from section 3.2. For analytical method two, we estimated the abundance of vocalisations by summing up the confidence scores of the observed vocalisations and used equation 4 with the estimate of $\omega$ from section 3.2. The posterior samples of $\rho$ and $\omega$ were used to estimate credible intervals on the estimates of abundance. We also calculated the proportion of detections and total confidence scores that were false positives and accounted for this as in Eqn 7.

## 3.4 *Simulation results*

The estimates of abundance from the methods with confidence scores had higher precision, but a little less accuracy when there was high unmodelled heterogeneity in the detection functions. The higher precision of estimates of abundance was evident at all statistical noise levels, and showed estimates from the model with confidence scores with confidence interval widths approximately 40% smaller (Table S2). This led to slightly lower coverage, especially at moderate (91% coverage) and high (87% coverage) levels of unmodelled statistical noise (Table S3). The estimates of abundance from confidence score models were unbiased when there was little unmodelled heterogeneity and had small negative bias at moderate (-3% bias) and high (-7% bias) unmodelled statistical noise levels (Figure 4, Figure S2, Table S1). This indicates that in situations with lower degrees of unexplained variation in confidence scores (lower statistical noise), the confidence model provides improved estimates. However, for high unmodelled heterogeneity in confidence scores, the model with threshold detections may provide a slightly more conservative estimate of abundance.

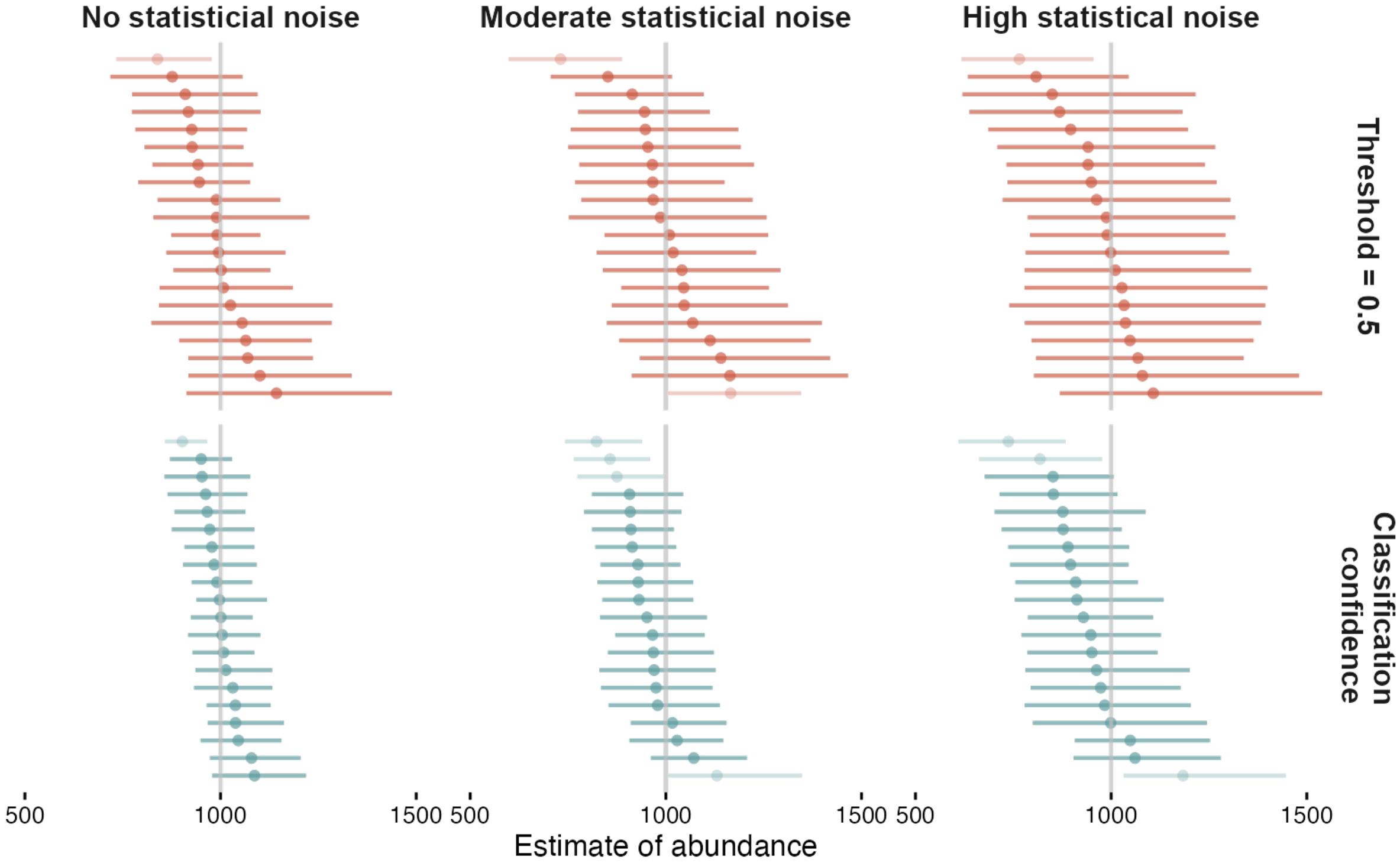

**Figure 4.** Estimated abundance and credible intervals for 20 randomly selected simulations for each noise level and analytical method. The points show the estimate of abundance and the bars the 95% credible intervals. Within each model type, simulations are ordered by their relative bias. Estimates with credible intervals that do not include the true value are shown paler. Rows show the analysis type for the detection function: (1) Logistic regression with detections over the threshold; and (2) Zero-inflated beta regression with the confidence scores. The true abundance was 1000 vocalisations (grey vertical lines).

## 4 Data collection and analysis

For illustration, the method was applied to real survey data. Here we describe the field data collection and analysis representing part one, the detectability survey, of our two-part framework.

### *4.1 Field data collection*

Data were collected in St Andrews, Scotland, UK (56.3366° N, -2.8160° W), using wild birds as the song source. Chaffinches *Fringilla coelebs* and wrens were identified singing in trees at the edge of open recreational grass areas within the St Andrews public parks and university grounds. The fieldwork took place between 3-16 June 2022 and was conducted between 9 am and 5 pm in good weather conditions (no rain and low wind). The observer recorded the songs with a mobile phone and recorded estimated distances from the tree or bush in which the bird was singing with a rangefinder (Nikon Buckmaster Laser 600 Rangefinder) or a trundle wheel. Distances ranged from 9 – 181 m between the source and the sensor. At each distance, song bouts were recorded for an average of 4.5 seconds (central 90% of recording durations 3.0 – 7.0 seconds). All areas surveyed are publicly accessible and typically there are people around. Therefore, the presence of the observer had a minimal impact on bird behaviour.

### *4.2 Bioacoustic detection and classification with BirdNET*

We used BirdNET (specifically, the BirdNET 1.0 web application) to detect and classify bird vocalisations in audio recordings (Kahl et al., 2021). BirdNET operates over non-overlapping segments of duration equal to three seconds. For each of these segments, BirdNET returns a vector with 984 entries ranging between zero and one, each corresponding to a confidence score for a different bird species. Given this vector, we extracted the confidence scores for the species of interest that was singing in each recording and ignored confidence scores of other species.

### *4.3 Acoustic Classification Detection model with bird data*

Here we describe how we fit the model to the confidences with known distances. It is not required to use the same model approach that we describe here, however, it is important that the model formally separates the probability of detection from the confidence scores. This can be achieved with a hurdle model, or a zero-inflated model with a truncated conditional model, where zero is not a possible response from the conditional model.

The confidence scores from the BirdNET algorithm are bounded by (0,1). An output of 0 represents a non-detection in our framework. There were also several outputs that were exactly 1. We therefore fitted a zero-one-inflated beta regression model, which allowed the probability of zeros and ones to vary with distance. There are three sub-models within this model. First, the probability of the confidence score being exactly zero or one. Second, the probability of being zero, conditional on being exactly zero or one. Third, the value of the confidence as a beta distribution, conditional on not being exactly zero or exactly one. Given a beta distribution cannot accommodate values of exactly 0 or 1 and only [0,1], this acts as a hurdle model.

Given some individual birds were recorded at several distances in the detectability survey, there could be non-independence of these confidence scores, due to similarity in the individual bird’s vocalisations (Knight and Bayne 2019). Therefore we added a variable denoting individual bird as a random effect and we used leave-out-bird-out cross-validation to assess the models. The intention of using individual bird as a random effect was not to estimate detections or confidence scores for individual birds, but rather to estimate the best population-level function that was not overly influenced by non-independence within each bird. We implemented this with the *brms* package (Bürkner 2017) in R using Stan (Carpenter et al. 2017). We describe the model selection and validation further in the supplementary methods.

## *4.4 Species classification*

The dataset used for analysis consisted of 168 chaffinch recordings from 32 individual birds with a median of 4 recordings per individual bird. There were 80 wren recordings from 23 individual birds with a median of 2 recordings per individual bird. Confidence scores were strongly inflated by many values near 1 and near 0 (Figure S3).

## *4.5 Acoustic Classification Detection model with bird data*

There was a good fit to the average confidence values with the zero-one-inflated beta distribution. The expected value of the acoustic classification detection function reflects changes in probability of detection and also changes in confidence conditional on detection. The acoustic classification detection function declined with distance between the bird and the sensor (Figure 5). Average confidence scores for wrens were higher than for chaffinch at all distances (Figure 5) and wren also had higher $\hat{\omega}$ and higher uncertainty in $\hat{\omega}$ (Figure 5). The coverage of the prediction intervals for data points from the removed individual birds (leave-one-bird-out cross validation) included 90-100% of all observations (Table S4).

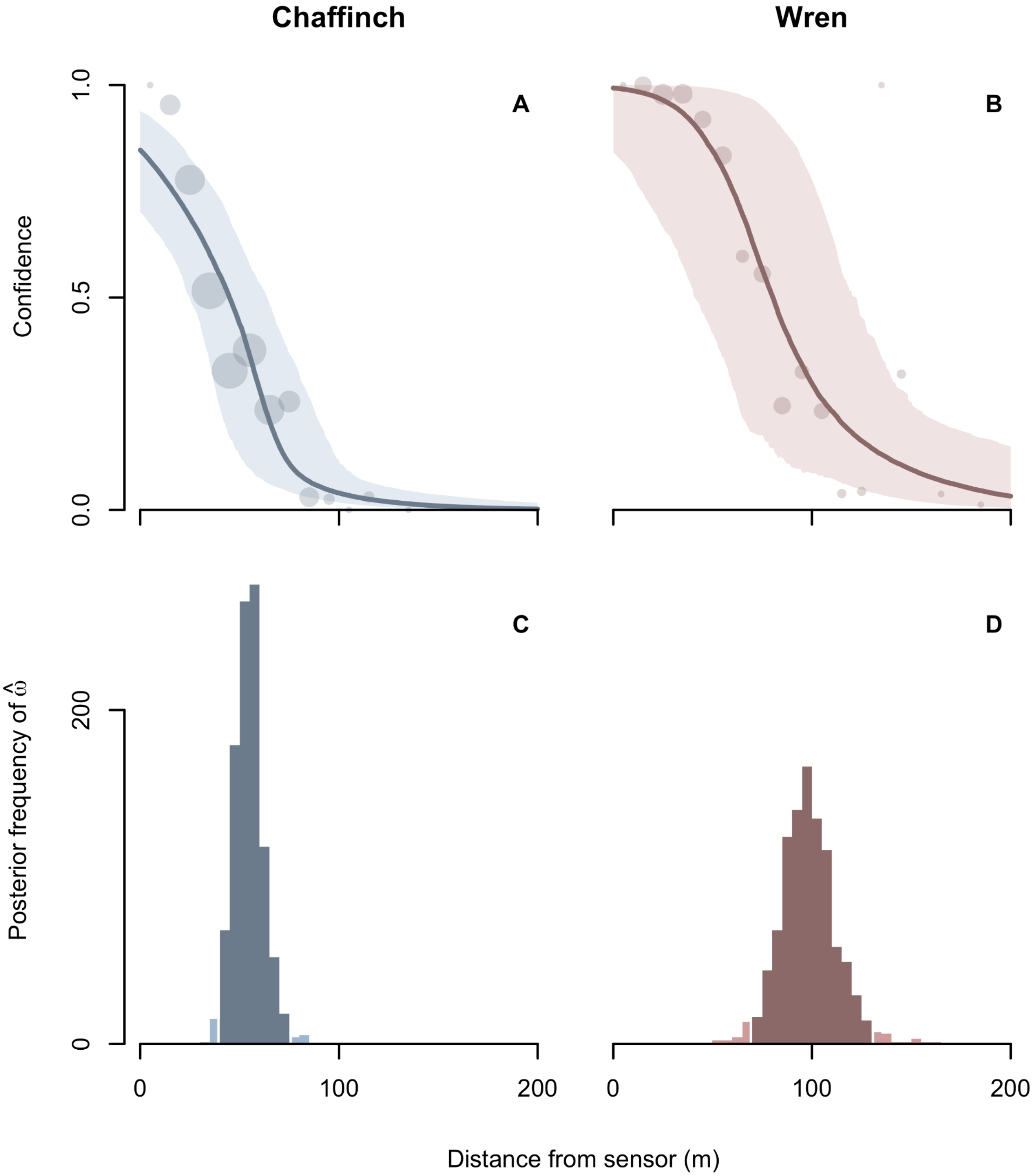

**Figure 5.** Models fitted to observed data for Chaffinch *F. coelebs* (left column in blue) and wren *T. troglodytes* (right column in pink). The top row (A, B) shows the expected values (median posterior expectation, solid line) and 95% credible intervals (pale shaded area) of the expected confidence score detection function with respect to distance from the sensor. The dots indicate the average confidence score of the raw data, grouped into 10m distance categories for comparison with the fitted model. The lower row (C, D) shows posterior distributions of $\hat{\omega}$ the estimated radius of the effective detection area. The darker bars in the centre (delimited by a white break line) show the extent of the 95% credible intervals for $\omega$ across 1000 draws from the posterior distribution.

# 5 Discussion

We have presented an innovative method that builds upon established distance sampling techniques to provide a framework for estimating detectability from single acoustic sensors. The key advantages of this approach are that: 1) it uses the confidence information from classifiers, allowing more accurate and precise estimates of detectability and 2) it can estimate detectability from a small experimental subset and apply these estimates to a broader array of ‘main survey’ single sensors, and 3) it does not need to assume detection probability is 1 at the sensor and estimates this probability from the detectability survey (Potts et al. 2012; Buckland et al. 2006; Amundin et al. 2022). These three advantages enable this approach to be efficient and scalable, offering a practical solution for monitoring wildlife populations at large spatial scales or with limited resources. This efficiency is due to both the use of inexpensive and standard equipment for single sensors, without requiring localisation from a complex array. We present this framework as a starting point from which the scientific community can develop and refine, ensuring continuous improvement and broader applicability.

In our detectability survey the raw data had high variation in confidence at any given distance which we replicated in the simulations. Therefore, estimating the distance given a confidence score is almost impossible. However, this is not a problem for this approach, as we do not estimate distance to each sound as some other studies have done (Yip et al. 2020; Hedley et al. 2021; Darras et al. 2018; Sebastián-González et al. 2018). Our approach only requires that we can estimate the expected average confidence at a given distance and across the survey area and that we have a sufficient sample size for these average expectations to be reliable.

One key feature of this method is the use of confidence scores from species identification classifiers. Using these estimates from the experimental survey and applying them to the main survey requires consistency in classifier usage, performance, and other conditions across both surveys. The method can be conducted separately for different species, habitats, environmental conditions, hardware, and software. Alternatively, these factors could be added as covariates in a distance sampling model. It is important that the same species classifiers are used for the detectability survey and the main survey. This analytical framework could be enhanced by adapting classifiers to produce confidence scores that are more closely linked to detection distance (Knight and Bayne 2019; Knight et al. 2017b). Importantly, it is not required that the acoustic metric modelled as a function of distance be bounded by (0,1). Therefore, any acoustic metric that declines with distance can be used as a response, e.g. signal-to-noise ratio or relative sound level (Yip et al. 2020). However, the equations in this paper would need to be adjusted if the classification metric is not bounded (0,1); the current versions are not sufficiently general.

Another consideration for similarity between the detectability survey and the main survey is that the length of acoustic recordings are similar. For example, if detection/non-detection of a species is governed at the 10-second level in the main survey, this should be kept consistent for the detectability survey. If classifier decisions are made on recording segments of different lengths between the two surveys, this may affect both detection/non-detection and confidence scores. However, this can be simulated post-hoc in the detectability survey data by segmenting recorded data into detections of the correct length (e.g., 10-second segments including singing could be randomly selected from a 30-second recording). In such cases, and in order for the detectability survey to replicate potential random placement of vocalisations within recordings, segments can be chosen with randomly selected start points that may include the start, end, or entirety of a given vocalisation.

Estimating detectability is a way to explicitly quantify false negatives, however false positive observations are typically not considered in many ecological analyses. Acoustic detection data using machine learning classifiers are prone to false positive classifications, particularly when considering all confidence score values without applying a threshold (Balantic and Donovan 2020; Knight et al. 2017b). However, false positives are not necessarily problematic if their rate is well understood and appropriately accounted for in the analysis (Chambert et al. 2015; Knight et al. 2020). Accurate estimation of the proportion of total confidence scores that are false positives is critical for adjusting density estimates to obtain unbiased results. To achieve accurate estimation, the sample of data selected for validation is required to be representative of the full dataset and one way to achieve this is with random selection.

Here we have presented a simple example with no covariates in detectability. However, in reality many factors can lead to variation in detectability, for example: habitat (Johnston et al. 2014; Cooke et al. 2020; Yip et al. 2017), weather (Bas et al. 2008), time of day (Morelli et al. 2022), and season (Anderson et al. 2015). This framework can be extended to incorporate a range of covariates to estimate heterogeneity in detectability. It is critical that the detectability survey data and the main survey data include the same covariates. We suggest that the most useful models could incorporate acoustic characteristics as covariates, such as background noise (Haupert et al. 2023). Any covariates that reduce unmodelled heterogeneity in the confidence scores will improve the estimates of abundance of vocalisations.

The method developed here is applicable to a variety of different survey designs. This overall method has broad applications to situations where an experimental design can be used to estimate acoustic detectability (Yip et al. 2020; Buckland 2006) and these estimates applied to a more extensive sparse array of sensors, enabling efficient data collection. Alternatively, a single survey that combines a dense array with a sparse array can be used for both the detectability survey and the main survey. However, there is an advantage of using this method with a detectability survey that has manually-collected data, because distances can be selected to enable a more accurate estimate of the detection function (Buckland et al. 2015).

In conclusion, our framework advances the field of acoustic monitoring, building on traditional distance sampling methods to model confidence scores and extending estimates of detectability to single sensors. By using classifier confidence scores, this approach not only improves the precision of detectability estimates but also provides a scalable solution across extensive sensor arrays, providing a pragmatic approach for large-scale monitoring. This framework is applicable across a range of ecological scenarios and we believe could have broad utility.

## Acknowledgments

TAM thanks partial support by CEAUL (funded by FCT - Fundação para a Ciência e a Tecnologia, Portugal DOI: 10.54499/UIDB/00006/2020). VL thanks partial support by the EU MSCA Doctoral Network "Bioacoustic AI" project (BioacAI, 101071532) and by the CNRS REEDS project. We thank the following individuals for useful conversations and comments on earlier drafts of this paper: Ben Baer, David Borchers, Simon Wotherspoon, Alex Lees, Mark Wilson, and Tom Bradfer-Lawrence.

## Ethics

The data collection was approved by the Ethics Committee of the School of Biology at the University of St Andrews.

## Author contributions

Conceptualisation: AJ, VL, TAM. Data collection: BS, SB. Formal analysis: AJ, MC, BS, SP. Methodology: AJ, MC. Visualisation: AJ. Writing - original draft preparation: AJ. Writing - reviewing and editing: All coauthors.

# Supplementary text

## Background on conventional distance sampling

Distance sampling is a well-established method to estimate detectability of individual animals or their cues (Buckland et al. 2015). These cues can include vocalisations, or other cues that can be transformed to animal density through information about the per-animal rate of production of cues (Marques et al. 2013). A *detection function* is fitted to describe the change in number of cue detections with distance. This detection function can be used to estimate the detectability of acoustic cues at different distances from the observer/sensor. Integrating under this detection function provides an average detectability within a given distance, which can be converted to an effective detection radius $\hat{\rho}$ and a corresponding effective survey area (Marques et al. 2013; Buckland et al. 2015). Covariates can be added to estimate detectability under different environmental conditions, like time of day, or habitat, or for different organism characteristics, for example, size or sex. The key assumptions of conventional distance sampling are:

1. Cues are distributed randomly with respect to the observer/sensor.
2. A cue at the location of the observer/sensor will always be detected.
3. Animals do not move in response to the observer/sensor.
4. Distances are measured accurately.
5. Detections are independent.

Each of these assumptions can be relaxed with additional data and adaptations to the analysis (Glennie et al. 2021; Borchers et al. 2010), but they are all required for the simplest version of distance sampling. When all the relevant assumptions are met and an appropriate detection function is fitted, this distribution of detections can be used to estimate detectability of cues and be used to subsequently estimate cues per unit area and time. With an estimate of per-animal cue production rate, this can be converted to a density of individuals (Marques et al. 2011).

The detection function can be used to estimate the proportion of cues around each point that are detected. Here we consider a point count and a detection function $g(r)$ where $r$ is distance from the centre of the circle (the location of the acoustic sensor) to the sound source (i.e. the animal making the cue). Detectability in point transect distance sampling is often characterised by $\rho$. A circle radius $\rho$ defines an area which if it was perfectly surveyed (i.e. all cues detected) one would detect as many cues as were detected up to a maximum detection distance, *i.e.* it is equivalent to surveying the full point count area with imperfect detectability. $D_{c,k}$ the ‘density’ of cues at a single point $k$, defined as number of cues per unit area per unit time, can then be estimated by (Buckland et al. 2015):

Equation S1:

$$\hat{D}_{c,k} = \frac{n_{c,k}}{T_k \, \pi \, \hat{\rho_k}^2}$$

where all parameters relate to point $k$: $n_{c,k}$ is the number of detected cues, $T_k$ is the total survey time, $\hat{\rho_k}$ is the radius of the effective area surveyed and $\pi\hat{\rho_k}^2$ is the effective area surveyed (here $\pi = 3.14$ rather than the function of distributions of densities). As different points $k$ typically have different detectabilities defined by $\hat{\rho_k}$, then we can estimate an average density of cues $\hat{D}_c$ by taking the average across all points:

Equation S2:

$$\hat{D}_c = \frac{1}{K\pi} \sum_{k=1}^{K} \frac{n_{c,k}}{T_k \, \hat{\rho_k}^2}$$

This can be further extended to allow the effective radius of detection to vary by individual cue $i$, for example when the detection function is modelled as a function of individual covariates:

Equation S3:

$$\hat{D}_c = \frac{1}{K\pi} \sum_{k=1}^{K} \frac{1}{T_k} \left( \sum_{i=1}^{n_{c,k}} \frac{1}{\hat{\rho}_{k,i}^2} \right)$$

where the effective detection radius $\rho_{k,i}$ varies by point $k$ and cue $i$. Thus the inner sum is over the $n_{c,k}$ cues recorded at point $k$. If $n_{c,k} = 0$, that sum should be set to zero.

Using either of the methods above to estimate $\hat{D}_c$, the abundance of animals with the survey area can be estimated:

Equation S4:

$$\hat{N} = \frac{A\hat{D_c}}{\hat{\eta}}$$

where $\hat{\eta}$ is an estimate of the average number of cues produced by an animal per unit of time and $A$ is the area (in the same units as $\hat{\rho}^2$).

## Simulations

Here we provide further details of the simulations used in this paper.

### *Simulating the detectability survey*

We simulated the detectability survey by generating simulated detections and confidence scores for 100 vocalisations. We simulated the distances of these as uniformly distributed within 200 in relation to a sensor. There were two processes in the simulation: a) the probability of detection, and b) the confidence score conditional on detection. For these, we simulated a synthetic species which approximately matched the raw data collected for the wrens. For the probability of detection, a) we simulated this as a half-normal distribution with probability 1 at distance 0 and a scale parameter of $\sigma = 220$m. We simulated the confidence score conditional on detection as a hazard rate with confidence 1 at distance 0, and a scale parameter $\sigma = 115$m and a shape parameter $b = -2.5$. We simulated three statistical noise levels on these relationships, designed to represent variation in the acoustic signal. We added random variation to logit-transformed values from both processes a) and b) by adding a draw from a normal distribution. We selected three different variances of normal distribution: i) no statistical noise (standard deviation = 0); ii) moderate statistical noise (standard deviation = 1); and iii) high statistical noise (standard deviation = 2). The same level of statistical noise was applied to both processes a) and b). The first level had no variation to these deterministic relationships, which is not realistic, but enables us to test the models in this scenario with a clean data-generating process.

### *Simulating the main survey*

We simulated the main survey data by generating simulated confidence scores for 1000 vocalisations for each of two synthetic species. We simulated the distances as radially distributed (more at greater distances) within 200 m from a sensor. For each of the simulations, the data simulation process conditional on distance matched the data generation in the detectability survey. However, in analyses of these data, the distances were considered unknown as would be the case with real field data.

We additionally added false positives to the simulation of the main survey data. These were added to represent an average of 10% of the detections. The confidence scores of the false positives were generated with a Gaussian distribution with a mean of -1.5 and a standard deviation of 2, and these values were inverse-logit-transformed. Therefore, most confidence scores from false positives would be small, however larger values were still possible.

Overall, we had three different simulations from each combination of three levels of statistical noise on the data generating process and all three simulations had false positives.

## Details on estimating uncertainty

It is important to estimate uncertainty that accounts for all sources of uncertainty, including sampling variation and precision on the fitted models. When estimating the abundance of cues using equation 8, there are two sources of sampling variation from the main survey ($c_{k,i}$, $\hat{\theta}$) and one modelled estimate with precision ($\hat{\omega}$). We propagate the variation from each of these three to the estimate of abundance.

We captured variation in $\hat{\omega}$ by randomly selecting 200 draws from the posterior distribution of $\omega$. We captured variation in $c_{k_i}$ (and implicitly in $n_{c,k}$) by bootstrapping. The simulation of the main survey involved 10 points each of which had a number of calls within the 200 m radius of $r_{max}$ selected from a Poisson distribution with mean 100. The false positives were randomly assigned to points. For each of the 200 bootstrap resamples, we selected 10 points with replacement and used all the data from each point in each time it was selected. From this bootstrap resample of the 10 points, we calculated the $n_{c,k}$ and the sum of $c_{k,i}$ for all observations. This resulted in 200 estimates of the total $n_{c,k}$ across all points and 200 estimates of the total $c_{k,i}$ confidence scores across all points. We captured variation in $\hat{\theta}$ with another set of bootstrap resamples. This should be conducted by bootstrapping again on points with the random sample of observations selected for validation. Here we used the whole of the dataset, so it was a bootstrap as described above. This resulted in 200 estimates of $\theta$.

We combined together the variation to estimate uncertainty by calculating the estimated abundance 200 times, with the 200 estimates from the three sources of variation. These were randomly associated with each other, without any ordering. The point estimate of abundance was taken as the median of these 200 estimates and the uncertainty from the 2.5th and 97.5th quantiles of the 200 abundance estimates. The same process was conducted to estimate uncertainty for both methods.

The relative contribution of these three sources of uncertainty will vary depending on the dataset. These simulations were designed without any variation across the 10 points, so the contribution of variation in sampling across points is small. However, in the real world this element of variation is likely to be proportionally much larger as there is inherent heterogeneity across environments and sampling points. In this simulation, we used all the data to estimate false positive rate and again this was even across points, so in this situation the contribution of variation in false positive rates is small. However, in the real world this may be larger and in order for this to be reliable, it is critical to have a sample that is representative. The simplest way to achieve a representative sample is to validate the species identification of a random sample of all detections. In this simulation, the uncertainty around the acoustic classification detection function is the largest contribution to the overall uncertainty. In a real world simulation, the uncertainty in the acoustic classification detection function will depend on the amount of data, the distribution of distances in the dataset, the strength of relationship between distance and detection or confidence scores, and the inclusion of covariates such as background noise that describe the variation.

When analysts are using estimates of cue rate to estimate abundance of animals instead of vocalisations, it is important to consider variation around the average cue rate. This variation may be partly a function of sampling variation, and partly driven by inter-individual and intra-individual heterogeneity in cue rate. Uncertainty in the average cue rate can be calculated with a bootstrap approach, resampling the cue rate information in units of independence. These units of independence might lead to resampling ‘focal follows’ of individual birds or information from tags from individual cetaceans. Biologists with knowledge of species behaviour should define these units of independence for cue rate estimation. Bootstrap resampling of these cue rate data, using the units of independence as the bootstrap units for resampling, will lead to a distribution of average cue rates. This distribution describes the uncertainty and variation in the estimates of average cue rate. These bootstrap estimates of average cue rate $\hat{\eta}$ can be randomly paired with the bootstrap estimates of vocalisation abundance to estimate uncertainty in the abundance of individual animals.

## Model fitting details for field data

Here we describe how we fit the model to the confidences with known distances (Figure 1C). This can be achieved with a variety of different model types and model selection protocols; it is not required to use the same model or model selection approach that we describe here.

The confidence values from the BirdNET algorithm are bounded by (0,1) with many values near 0 and 1. The BirdNET algorithm can return values that are one (to the decimal place resolution), but not values of zero. There are values of exactly zero in our data which are derived from BirdNET not classifying the species of interest and a manual zero being entered. It is critical that these are retained in the data analysis. Given the bounded responses of (0,1) with additional values at zero and one, we therefore fitted a zero-one-inflated beta regression model. This model allows the probability of zeros and ones to vary with distance. We implemented this with the *brms* package (Bürkner 2017) in R, which fits models using Stan Bayesian software (Carpenter et al. 2017). If this framework is used with a different response variable (i.e. not confidence) that is not bounded (0,1), then further care will be required about the non-detection values and estimating the upper bound (which is required to calculate $\hat{\omega}$ from the acoustic classification detection function).

We fitted two different models to the data. First, we fitted a zero-one-inflated beta regression to the original confidence values, combined with the zeroes from non-detections. However, many of the high and low values were not exactly zero or one. Therefore, to accommodate the strongly bimodal distribution, we fitted a second zero-one-inflated beta regression after adjusting confidences $<0.05$ and $>0.95$ to exactly 0 or 1, respectively. We adjusted the data and ran the models for each species separately.

We also fitted models accounting for non-independence of the recordings from the same individual at different distances. The data contain multiple recordings from the same individual at different distances, which could introduce pseudoreplication if there are characteristics of the individual bird’s song or the environment that affect the confidence. Therefore we repeated the two models described above, but additionally allowing individual bird random effects. This led to four categories of model for each species.

The four types of models each had four fixed effect parameters to be estimated (a zero-inflation probability, a one-inflation probability, and two beta distribution parameters). We fitted models with each of these parameters being estimated either as a constant, or a function of distance. Including every combination of intercept/distance for each parameter led to a total of $2^4 = 16$ models for each category of model. This led to a total of 64 models fitted for each species.

We ran every model within *brms* and then for each of the four model types we selected the optimal combination of distance covariates by looking for the model with the highest leave-one-out cross validation. In almost all cases there was evidence that distance was an important covariate for all parameters. In the few situations in which this was not the case, the fully parameterised model was almost as good. Therefore, here we only present results using distance as a covariate for all parameters in all models. We then selected the best of each of these four model categories and subsequently used a more rigorous and more computationally intensive model validation procedure to compare across these four models. We assessed model fit by sequentially removing individual birds from the analysis and refitting the model on the other individuals and then comparing the removed data to the predictions from the model. First, we assessed mean-squared-error between the observed confidence scores and the expected confidence scores. Second, we assessed whether the observed confidence scores fell within the prediction intervals (coverage). This procedure is similar to the leave-one-out cross-validation, however it additionally accounts for the non-independence of confidence scores for an individual bird on a given day.

Performing model selection across all these four categories led to in almost all cases the saturated model performing best, with all four parameters a function of distance. In one case, the model with three parameters as a function of distance performed best, but the model with distance as a function of four parameters was almost as good. The fact that distance is a key covariate of the zero-inflation probability, suggests that distance affects detection probability of BirdNET. The fact that distance is also important for the other three parameters, suggests that distance affects confidence, conditional on detection. From here on we use the saturated models for each species and each of the four model categories.

Selecting the saturated model for each species and each model category, we compared performance of the model categories. Within each species, the results indicated similar performance across all models. Chaffinch had slightly lower sum-of-squared-error without the random effect, and wren with the random effect. The high and low thresholds of values $<0.05$ and $<0.95$ snapping to zero and one, respectively, made no observable difference to the results (Table S3). Coverage of prediction intervals for removed individual birds was extremely high, >0.98 across all models and both species.

Given the similar performance, there was no need to use the model with the high and low confidence thresholds (0.05 and 0.95) being snapped to zero and one, respectively. We also have reason to expect correlation among individuals. Therefore, as the final model, we used the model with the raw confidence scores and with individual bird as a random effect.

# Supplementary Figures and Tables

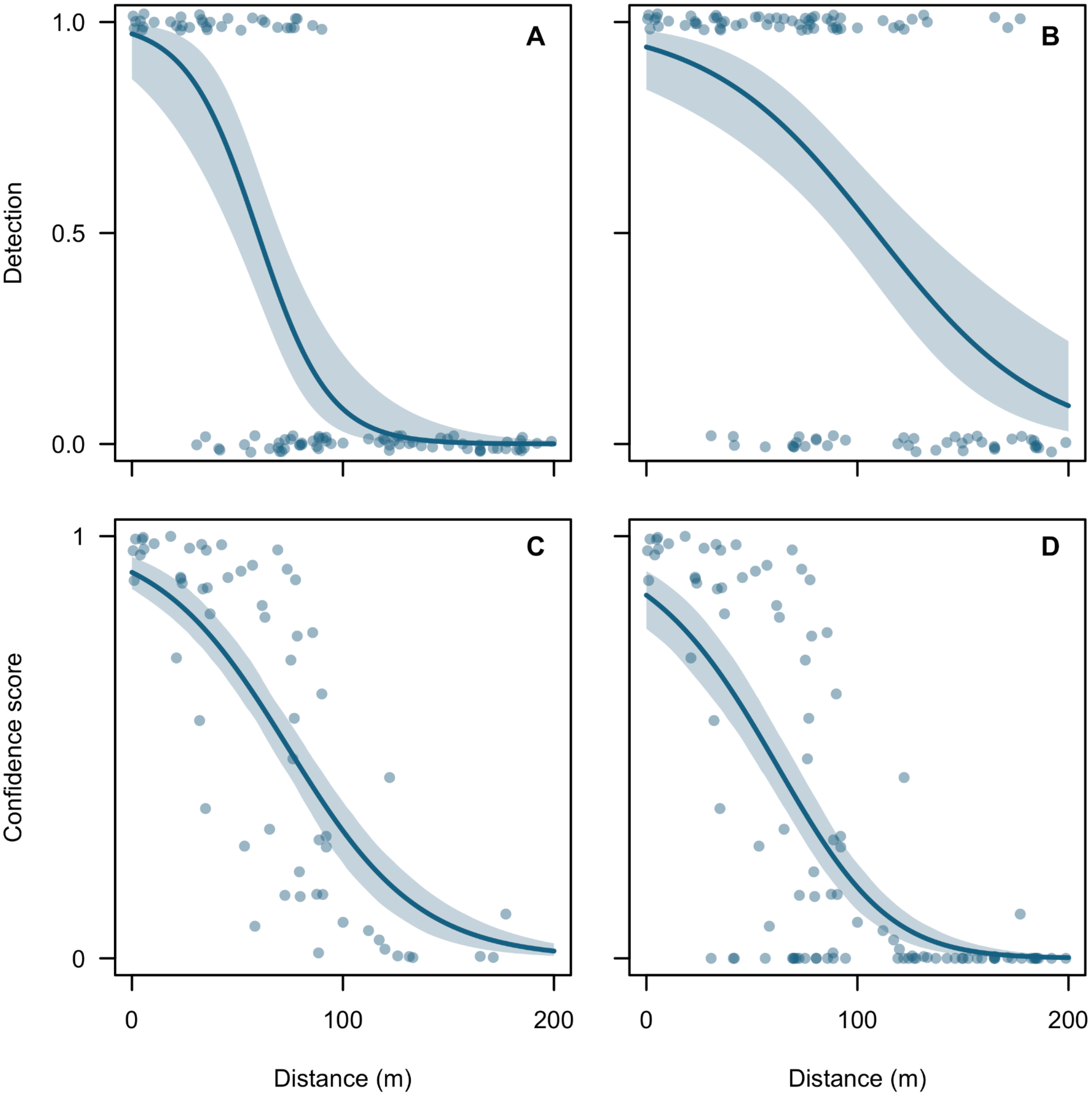

**Figure S1**. Simulated data showing change in probability of detection and confidence score with distance. A) Logistic regression fitted to detections of the species with a confidence score greater than 0.5. Detections with a confidence score below this threshold were considered non-detections. Here and for all panels the dark blue line shows the point estimate relationship and shaded area represents 95% confidence intervals around the expected value. B) Logistic regression fitted to all detections of the species, regardless of confidence score. C) Beta regression of the confidence score changing with distance for detected calls. This does not need to be a beta regression and could be a linear, logistic, or even a non-parametric regression. D) Hurdle model with binomial logistic regression, followed by beta regression. The line shows the expected value for each distance (the product of the expected probability of detection and the expected confidence score). Confidence intervals were calculated by simulating from the covariance for each of the two models and combining these.

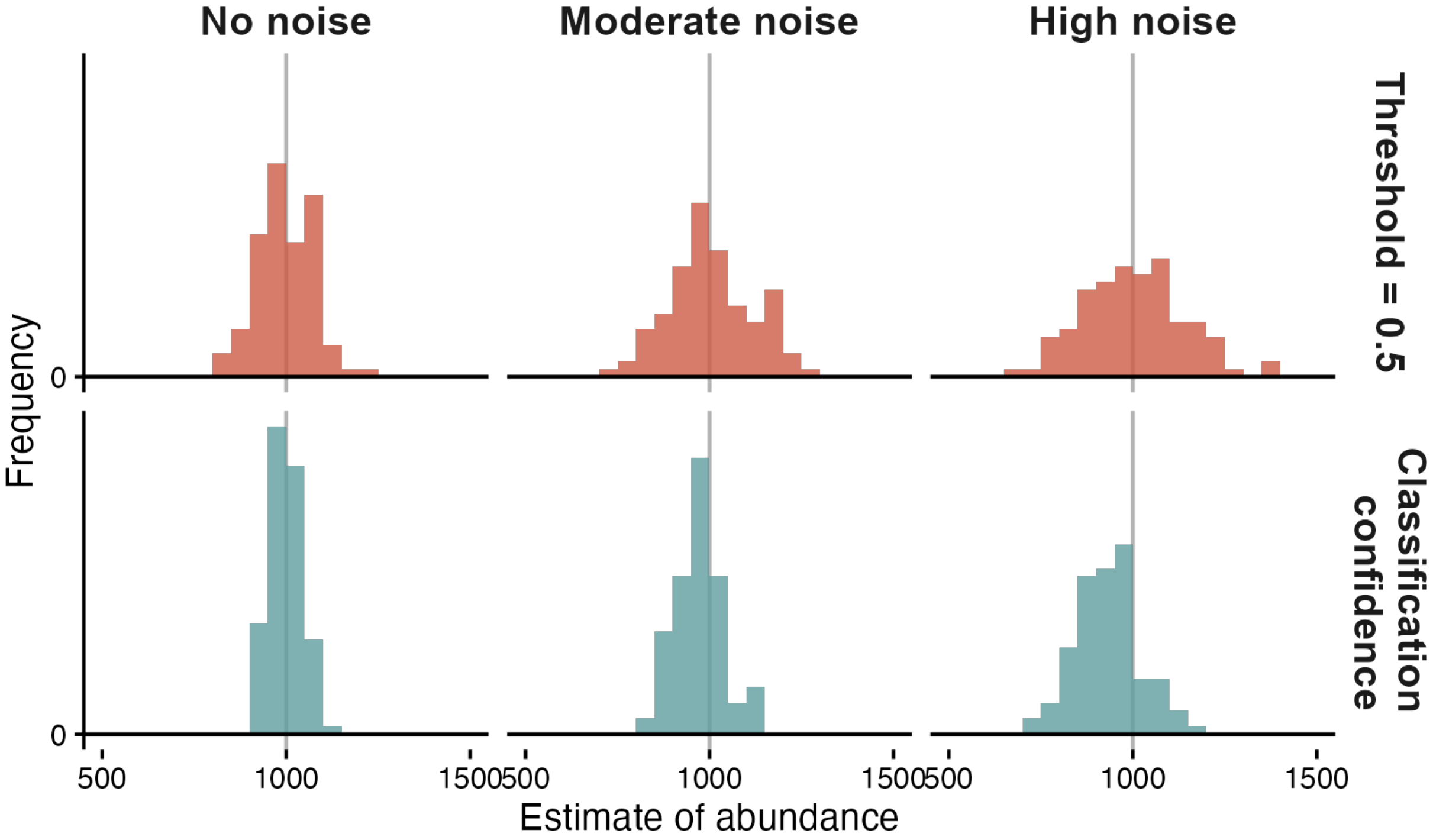

**Figure S2.** Histograms of estimated sigma of the half normal for 100 simulations and using different simulated data types and different levels of noise. The true abundance was 1000 and 100 simulations were conducted for each panel.

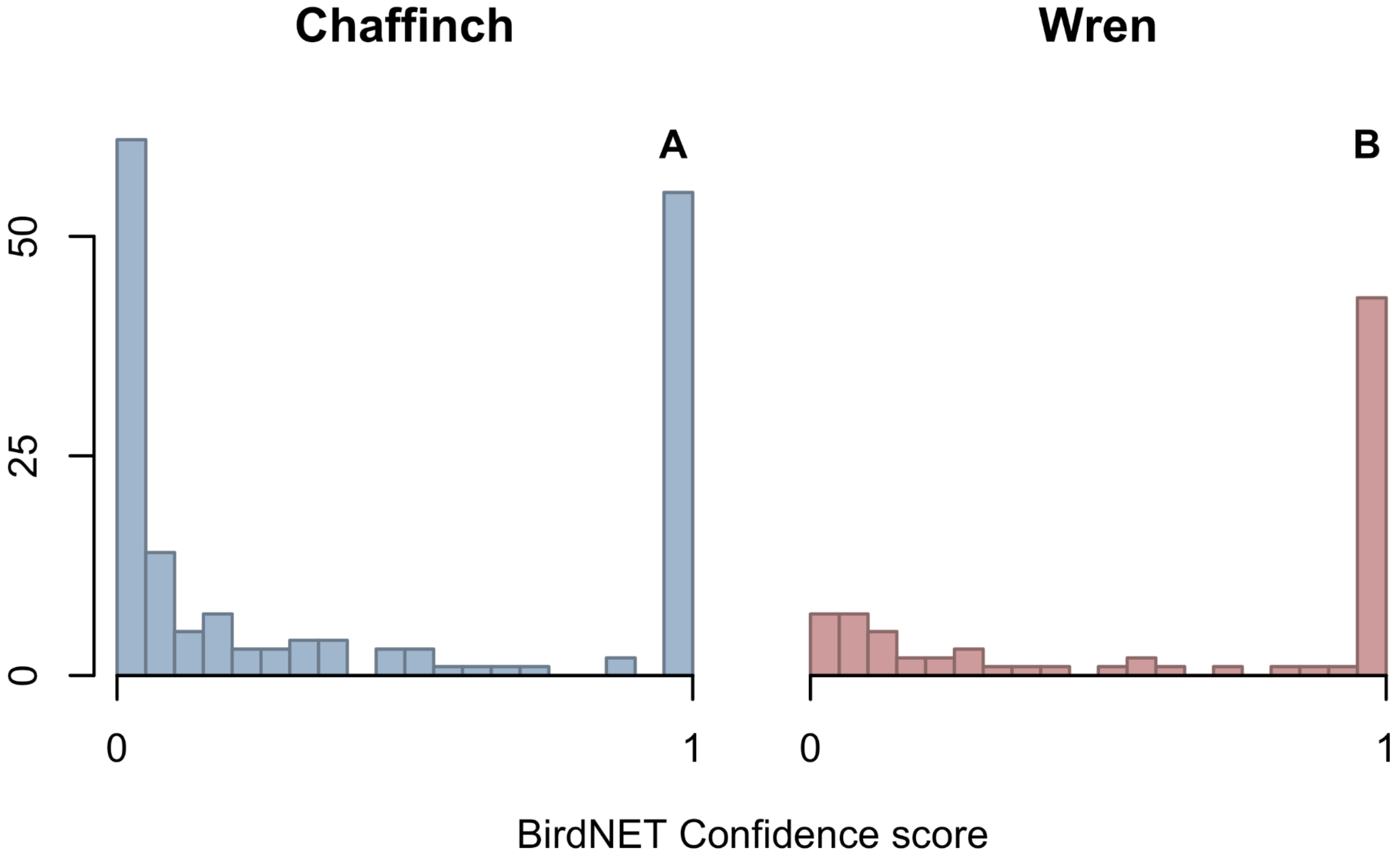

**Figure S3**. Distribution of raw BirdNET confidences for A) chaffinch *F. coelebs* and B) wren *T. troglodytes*. Several values in the highest category were exactly one (chaffinch 100% and wren 95%), whereas fewer of the values in the lowest category were exactly zero, representing non-detections with the BirdNET algorithm (chaffinch 28% and wren 43%). Therefore those in the lowest confidence band represent values from two different sources: zeroes from non-detections, and low confidence values from detections.

**Table S1**. Mean relative bias for each of the six categories from 100 simulations for the data simulated to reflect the wren detection function. Mean relative bias was calculated as a mean across all 100 simulations of the relative bias: $(\hat{\sigma} - \sigma)/\sigma$. Therefore a mean relative bias of 0.10 represents an average $\hat{\sigma}$ that is 10% higher than the true value.

| | | Noise level | | |
|---|---|---|---|---|
| | | No noise | Moderate noise | High noise |
| Data and model type | Detection Threshold | 0.00 | 0.01 | 0.00 |
| | Confidence scores | 0.00 | -0.03 | -0.07 |

**Table S2**. Mean confidence interval size for estimates of abundance for each of the six categories from 100 simulations for the data simulated to reflect the wren detection function. These were calculated as the mean width of the 100 confidence intervals.

| | | Noise level | | |
|---|---|---|---|---|
| | | No noise | Moderate noise | High noise |
| Data and model type | Detection Threshold | 340 | 445 | 555 |
| | Confidence scores | 189 | 256 | 351 |
| Confidence score confidence interval width as a percentage of the detection threshold confidence interval width | | 56% | 58% | 63% |

**Table S3**. Mean coverage proportion for each of the six categories from 100 simulations for the data simulated to reflect the wren detection function. These were calculated as the proportion of the 100 confidence intervals that contain the true value.

| | | Noise level | | |
|---|---|---|---|---|
| | | No noise | Moderate noise | High noise |
| Data and model type | Detection Threshold | 0.97 | 0.93 | 0.93 |
| | Confidence scores | 0.95 | 0.91 | 0.87 |

**Table S4**. List of the four models run on real data. These were each run twice on the data from the two species separately. “Model type” is the type of model used to fit the data. “Data adjustments on response” lists any data processing that was required on the raw confidence values in order to fit that model. A blank square indicates no adjustments were made to the raw confidence values. The “individual RE” column indicates whether individual bird random effects were added to each component of the model. Blank cells indicate no individual random effects. SSE refers to ‘sum of squared errors’ Bold values in the four columns to the right indicate the lowest sum of squares or highest coverage in each column, respectively. The third row shows the final model used for the predictions in Figure 4.

| | | | **Chaffinch** | | **Wren** | |
|---|---|---|---|---|---|---|
| **Model** | **Data adjustments on response** | **Individual RE** | **SSE on expectations for removed individuals** | **Coverage on predictions for removed individuals** | **SSE on expectations for removed individuals** | **Coverage on predictions for removed individuals** |
| Zero-one-inflated beta regression | | | 23.8 | **1.00** | 6.5 | **0.98** |
| Zero-one-inflated beta regression | Moving values <0.05 and >0.95 to 0 and 1, respectively. | | 23.8 | **1.00** | 6.5 | **0.98** |
| Zero-one-inflated beta regression | | Yes | 24.0 | **1.00** | **6.2** | **0.98** |
| Zero-one-inflated beta regression | Moving values <0.05 and >0.95 to 0 and 1, respectively. | Yes | 24.2 | **1.00** | **6.2** | **0.98** |